\documentclass[aps,pra,reprint,longbibliography]{revtex4-2}
\usepackage{amsmath,amssymb}
\usepackage{graphicx}
\usepackage{siunitx}
\usepackage{booktabs}
\usepackage{xcolor}
\usepackage{float}
\usepackage{comment}
\usepackage{appendix}
\usepackage[hidelinks]{hyperref}
\graphicspath{{figures/}}
\usepackage{bm}
\usepackage{microtype}
\usepackage{url}
\begin{document}

\title{Quasi-Photon-Number-Resolved Joint Spectral Measurement of a Multiphoton Quantum Light Source}

\author{Aishi Barua}
\email{aishi.barua@uni-paderborn.de}
\affiliation{Department of Physics, Paderborn University, 33098, Paderborn, Germany}
\affiliation{Institute for Photonic Quantum Systems (PhoQS), Paderborn University, 33098, Paderborn, Germany}

\author{Timon Schapeler}
\affiliation{Department of Physics, Paderborn University, 33098, Paderborn, Germany}
\affiliation{Institute for Photonic Quantum Systems (PhoQS), Paderborn University, 33098, Paderborn, Germany}

\author{Lorenzo M. Procopio}
\affiliation{Department of Physics, Paderborn University, 33098, Paderborn, Germany}
\affiliation{Institute for Photonic Quantum Systems (PhoQS), Paderborn University, 33098, Paderborn, Germany}

\author{Tim J. Bartley}
\email{tim.bartley@uni-paderborn.de}
\affiliation{Department of Physics, Paderborn University, 33098, Paderborn, Germany}
\affiliation{Institute for Photonic Quantum Systems (PhoQS), Paderborn University, 33098, Paderborn, Germany}

\date{\today}

\begin{abstract}

Characterizing the spectral mode structure of multiphoton quantum states is essential for understanding and controlling the purity and brightness of quantum light sources. Here, we probe the joint spectral structure of a strongly pumped spontaneous parametric down-conversion (SPDC) source using higher-order photon detection events. By combining time-of-flight (TOF) spectroscopy with quasi-photon-number-resolved (QPNR) detection, we construct joint spectral distributions (JSDs) conditioned on higher-order photon correlations reaching at least eight photons in each arm. When post-selecting on equal signal and idler quasi-photon-number events, we observe progressive narrowing and circularization of the JSD as the measured photon number increases, indicating reduced spectral correlations. This behavior persists across different pump bandwidths and at all measured pump powers in the multiphoton emission regime. Furthermore, using a qualitative multimode Schmidt-mode model, we discuss how these higher-order photon pairs become increasingly dominated by the fundamental spectral mode of the SPDC state. Our results provide photon-number-resolved spectral information of multimode multiphoton SPDC states and establish an experimental route for probing their modal composition beyond traditional two-photon joint spectral intensity (JSI) characterization.

\end{abstract}

\maketitle

\section{Introduction}

Photonic quantum technologies depend on the generation, manipulation, and detection of nonclassical states of light characterized by photon-number statistics, correlations, and optical mode structure~\cite{obrien_photonic_2009,slussarenko2019photonic,Avenhaus2008,Pan2012,LawWalmsleyEberly2000,PhysRevLett.100.133601}. Among the  various quantum light sources, spontaneous parametric down-conversion (SPDC) has become one of the most established and versatile platforms, from the early observation of correlated photon-pair generation~\cite{BurnhamWeinberg1970} to the generation of heralded single photons~\cite{HongMandel1986}, entangled photon pairs~\cite{Kwiat1995}, high photon-number states~\cite{Harder2016}, squeezed states~\cite{PhysRevLett.57.2520}, and multimode squeezed states~\cite{Wasilewski2006,Christ2011}. This versatility makes SPDC an important resource for quantum communication~\cite{Naik2000}, photonic quantum information processing~\cite{fortsch2013}, multiphoton  interference~\cite{BellEggleton2018}, and quantum sensing~\cite{Brooks2026}. Ongoing improvements in brightness and mode control enable SPDC sources to access complex multimode multiphoton quantum states~\cite{Amooei2025,Luo2026,Goldschmidt2013}.

\begin{figure}[tb]
    \centering
    \includegraphics[width=0.5\textwidth]{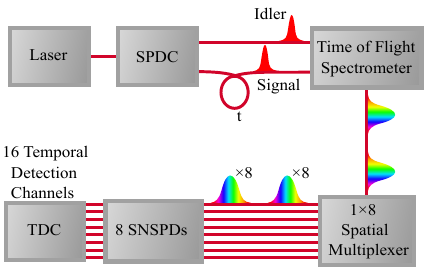}
    \caption{Conceptual overview of the higher-order joint spectral measurement scheme. $t$ is the temporal delay between the signal and idler photons such that they can be detected sequentially using the same superconducting nanowire single-photon detectors (SNSPDs). TDC, time-to-digital converter.}
    \label{small_setup}
\end{figure}

SPDC is a $\chi^{(2)}$ process where a pump photon is down-converted into signal and idler photons~\cite{BurnhamWeinberg1970}. The pump and phase-matching functions jointly influence the spectral correlations between signal and idler and the number of spectral modes~\cite{GriceWalmsley1997,ChristSilberhorn2012}. Tailoring the pump bandwidth and spatial mode, together with the material dispersion, interaction length, and phase-matching conditions, enables the generation of nearly factorizable, high-purity photon states~\cite{GriceURenWalmsley2001,Gerrits2011,Eckstein2011,christ2009,Scott2017,Shukhin2024,PhysRevLett.102.123603}. The spectral purity of generated photon pairs can be characterized by measuring their joint spectral intensity (JSI), an important figure of merit defined as the squared modulus of the joint spectral amplitude (JSA)~\cite{LawWalmsleyEberly2000}. By decomposing the JSA into orthogonal Schmidt modes, one obtains the Schmidt number ($K$), which quantifies the effective number of populated spectral modes and determines the heralded single-photon purity via $P = 1/K$~\cite{GriceURenWalmsley2001}. Since SPDC is a probabilistic process, the probability of higher-order photon-number events increases with gain~\cite{Luo2026}, and the traditional two-photon JSI may not directly reveal the presence of these higher-order photon-number contributions. Four-photon measurement studies have also shown that higher-order photon pairs contain spectral information beyond that accessible from the two-photon JSI~\cite{Gerrits2014,Bell2020}, and more recent work has extended such measurements to spectrally resolved higher-order photon statistics~\cite{Carvalho2025}; however, without simultaneously resolving the photon numbers of both signal and idler, the joint spectral distribution (JSD) at each measured photon number cannot be constructed. A theoretical work~\cite{QuesadaSipe2015} showed how time ordering affects nonlinear quantum optical processes and influences the JSA, yet it remains experimentally unclear how the joint spectral correlations appear for different higher-order photon numbers without averaging or subtracting the spectra of measured higher-order photon-number events~\cite{Gerrits2014,Bell2020}.

In this paper, we experimentally demonstrate quasi-photon-number-resolved (QPNR) higher-order joint spectral measurements of a strongly pumped multimode multiphoton SPDC source, reaching at least sixteen-photon coincidence events. As shown in Fig.~\ref{small_setup}, we combine time-of-flight (TOF) spectroscopy~\cite{Avenhaus2009} with QPNR detection~\cite{PhysRevLett.76.2464,Schapeler2022}, which allows us to study spectral characteristics of higher-order photon-number-resolved events. We study how the signal and idler JSDs change as the measured photon number increases, and theoretically model how different spectral modes contribute to these higher-order photon pairs, providing information beyond traditional two-photon JSI characterization. With this work, we perform QPNR spectral measurements by measuring at least eight photons individually for the signal and idler arm, extending joint spectral characterization beyond the two-photon and four-photon~\cite{Gerrits2014,Bell2020} regimes.

\section{Quasi-Photon-number-resolved joint spectral measurement}

\begin{figure*}
    \centering
    \includegraphics[width=\textwidth]{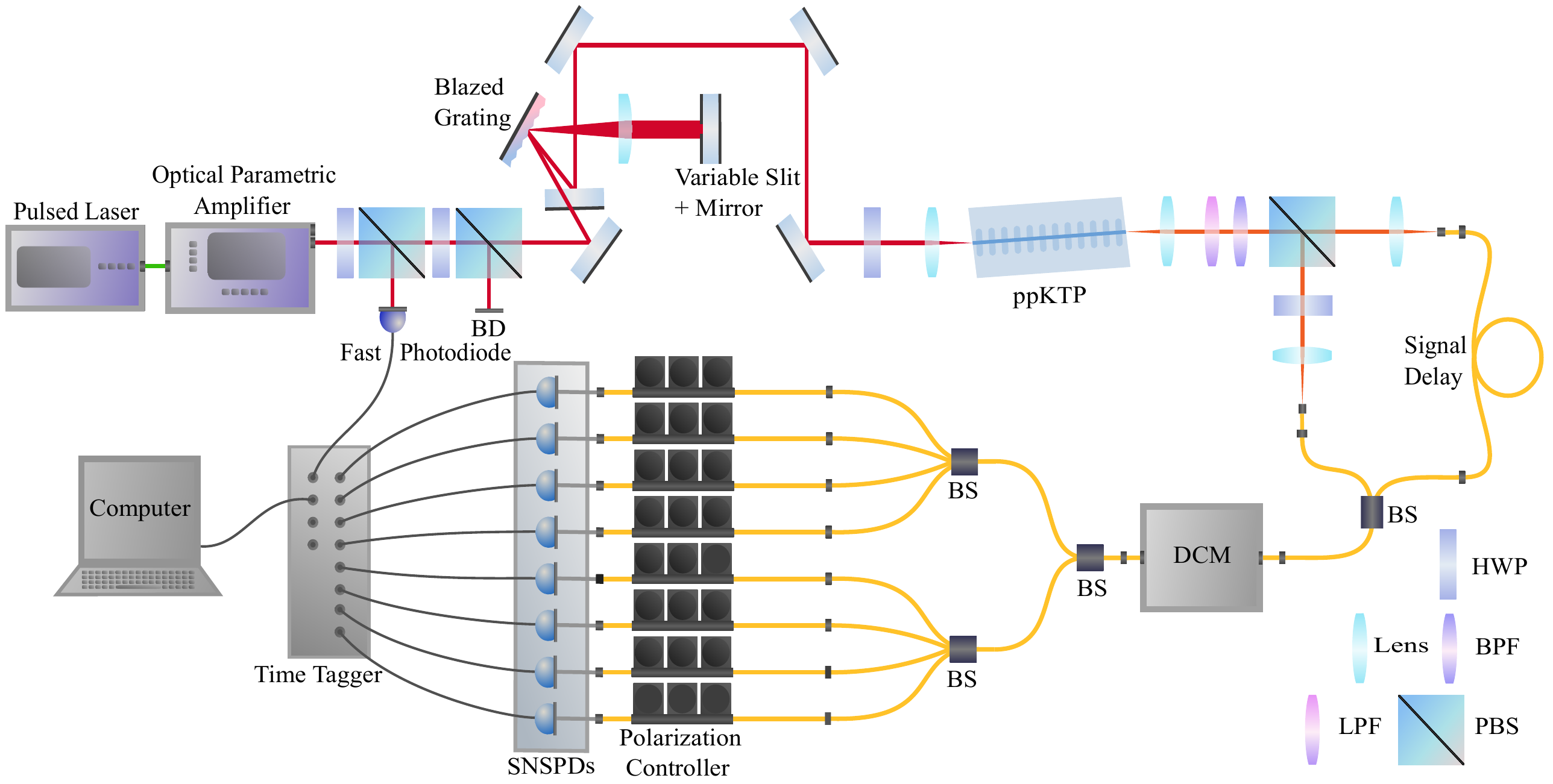}
    \caption{Schematic of the experimental setup for higher-order joint spectral measurements using a type-II SPDC source. The following abbreviations are used: ppKTP, periodically poled potassium titanyl phosphate; BD, beam dump; PBS, polarizing beam splitter; HWP, half-wave plate; LPF, long-pass filter; BPF, band-pass filter; DCM, dispersion compensation module; BS, beam splitter; SNSPDs, superconducting nanowire single-photon detectors.Through time multiplexing, a relative delay of \SI{493.9}{\nano\second} is introduced between the signal and idler photons so that they can be resolved sequentially by the same SNSPDs. }
    \label{exp_setup}
\end{figure*}

In order to study the higher-order JSDs, we use the experimental setup shown in Fig.~\ref{exp_setup}, which implements the measurement scheme conceptually shown in Fig.~\ref{small_setup}. A femtosecond pulsed laser (Onefive ORIGAMI XPS, NKT Photonics; \SI{579.7}{\kilo\hertz}) pumps an optical parametric amplifier (OPA), producing \SI{772}{\nano\meter} light that is coupled into a \SI{17.8}{\milli\metre} long periodically poled potassium titanyl phosphate (ppKTP) waveguide chip (AdvR Inc.) to generate degenerate signal and idler photon pairs centered at \SI{1544}{\nano\meter} via type-II SPDC. The chip facets were angle-polished at $8^{\circ}$ to suppress back-reflections. After the OPA, two half-wave plate (HWP) - polarizing beam splitter (PBS) stages are used, one to tap off the trigger reference and another to set the input pump power of the source. A folded $4f$-line setup, consisting of a blazed grating, a cylindrical plano-convex lens, and a combination of a variable slit with a mirror, is used to control the pump bandwidth. A HWP placed before the chip adjusts the pump polarization, while a combination of a long-pass filter (LPF) and a \SI{40}{\nano\meter} band-pass filter (BPF), placed after the chip, blocks the residual pump, transmits the generated photon pairs, and suppresses SPDC noise outside the spectral region of interest. The orthogonally polarized signal and idler photons are separated by a PBS, and a fiber delay in the signal arm introduces a relative delay of \SI{493.9}{\nano\second}. This time-multiplexed delay between the signal and idler photons allows both to be detected sequentially by the same superconducting nanowire single-photon detector (SNSPDs). The two fields are then recombined on a \(50{:}50\) beam splitter (BS), after which they propagate in the same spatial path while remaining separated in time. To measure spectral information, one BS output (Another BS output causes $50\%$ loss here) is sent through a dispersion compensation module (DCM) (FMT80-DCM, FS), equivalent to \SI{80}{\kilo\meter} of fiber, which maps wavelength to photon arrival time and thus acts as a TOF spectrometer. The spectral resolution of the TOF spectrometer is $0.016\mbox{--}0.020\,\mathrm{nm}$, limited by the timing jitter of the detection system. Its wavelength-dependent transmission ranges from \SIrange{11}{17}{\percent} (see Fig.~\hyperref[dcm]{\ref*{dcm}(b)} in the appendix).  For QPNR detection, the dispersed photons are split into eight detection channels by a spatially multiplexed network comprising one $1 \times 2$ and then two $1 \times 4$ single-mode fiber BS. Each channel includes a polarization controller (PC) and an SNSPD (Single Quantum), with efficiencies of \SIrange{87}{95}{\percent} and jitters of \SIrange{13}{20}{\pico\second}. Since each channel PC is shared by signal and idler photons, optimizing one polarization can increase loss for the other. We therefore optimize the PCs for the signal with the idler blocked, and then maximize the idler counts using a HWP with the signal blocked. After accounting for all losses in the setup, including losses introduced by the \(50{:}50\) BS, DCM, and spatial multiplexing network, the estimated detection efficiency per detector channel ranges from \SIrange{0.20}{0.31}{\percent} and from \SIrange{0.23}{0.36}{\percent} for the signal and idler paths, respectively. The wavelength-dependent loss of the DCM is accounted for in our analysis. Detection events from all eight SNSPD channels, in combination with the laser trigger, are recorded using a time tagger (Swabian Instruments; RMS jitter $6.9\mbox{--}7.5\,\mathrm{ps}$). The two temporally separated signal and idler detection windows provide total sixteen temporal detection channels per trigger, enabling simultaneous resolution of at least eight photons in each arm, i.e., sixteen-photon coincidence events. 

\section{Analysis of detected higher-order photon-number events}

Our measurement provides sixteen temporal detection channels per laser trigger, eight each for the signal and idler arms, as illustrated in Table~\ref{table1}. In this QPNR measurement, the photon number in each arm is estimated by counting the number of detector clicks within the relevant time window. Since two photons arriving at the same detector within same detection window cannot be resolved separately, the detected click number corresponds to the total number of registered detector events and is not necessarily equal to the incident photon number. Thus the joint signal and idler QPNR distribution is obtained; in combination with the TOF calibration, this joint distribution is spectrally resolved. In analogy to traditional two-photon JSI measurements, we focus our analysis on the diagonal entries of the joint QPNR distribution, i.e., coincident signal and idler events originating from the same trigger. For each trigger $r$, we post-select events with equal detected clicks in the idler (\(D_{\mathrm{i1}}\)\ldots\(D_{\mathrm{i8}}\)) and signal (\(D_{\mathrm{s1}}\)\ldots\(D_{\mathrm{s8}}\)) detectors, and assign an event to the $n$-click class only when $n_{\mathrm{i}}^{(r)}=n_{\mathrm{s}}^{(r)}=n$. For example in Table~\ref{table1}, five idler detectors and five signal detectors clicked for same trigger, and the event is assigned to the $n=5$ detected click number. Unequal events are excluded from the $n$-click-resolved analysis; they are indicated by dashes and the black dots show the detectors clicks. After the accepted triggers are assigned to their corresponding detected click number $n$, all events with the same value of $n$ are grouped. 

The detected arrival times are then converted to wavelength using the calibrated dispersion of the DCM. To construct the signal and idler spectra ($\lambda_{\mathrm{i,s}}$), the measured photon arrival times ($t_{\mathrm{i,s}}$) are mapped to wavelength using the time-to-wavelength relation,
\begin{equation}
    \lambda_{\mathrm{i,s}} = \lambda_{\mathrm{ref}} + \left(t_{\mathrm{ref}}-t_{\mathrm{i,s}}\right) \left|\frac{d\lambda}{dt}\right|,
\end{equation}
where $\lambda_{\mathrm{ref}}$ is reference wavelength and $t_{\mathrm{ref}}$ its corresponding reference arrival time, taken from the DCM calibration measurement (see Fig.~\hyperref[dcm]{\ref*{dcm}(a)} in the appendix). We linearly interpolate the DCM transmission measurements (see Fig.~\hyperref[dcm]{\ref*{dcm}(b)} in the appendix) and correct each spectral contribution by dividing by the DCM transmission $1/T_{\mathrm{DCM}}(\lambda)$. Finally, we construct two-dimensional higher-order JSDs for each detected click number $n$.

\newcommand{\click}{\ensuremath{\bullet}}
\newcommand{\noclick}{\phantom{\click}}
\begin{table*}
    \centering
    \setlength{\tabcolsep}{6pt}
    \renewcommand{\arraystretch}{1.15}
    \begin{tabular}{@{}c*{16}{c}c@{}}
        \toprule
        & \multicolumn{8}{c}{Idler detectors}
        & \multicolumn{8}{c}{Signal detectors}
        & \\

        \cmidrule(lr){2-9}
        \cmidrule(lr){10-17}

        Trigger
        & \(D_{\mathrm{i1}}\) & \(D_{\mathrm{i2}}\) & \(D_{\mathrm{i3}}\) & \(D_{\mathrm{i4}}\) & \(D_{\mathrm{i5}}\) & \(D_{\mathrm{i6}}\) & \(D_{\mathrm{i7}}\) & \(D_{\mathrm{i8}}\)
        & \(D_{\mathrm{s1}}\) & \(D_{\mathrm{s2}}\) & \(D_{\mathrm{s3}}\) & \(D_{\mathrm{s4}}\) & \(D_{\mathrm{s5}}\) & \(D_{\mathrm{s6}}\) & \(D_{\mathrm{s7}}\) & \(D_{\mathrm{s8}}\)
        & \(n\) \\
        \midrule

        1
        & \click   & \click   & \click   & \noclick & \noclick & \click & \click   & \noclick
        & \click   & \click   & \noclick & \click   & \noclick & \click & \noclick & \click
        & \(5\) \\
       
        2
        & \noclick & \click    & \noclick  & \click   & \click   & \noclick & \noclick & \noclick
        & \noclick & \noclick  & \click    & \noclick & \noclick & \noclick & \click   & \noclick
        & \textemdash \\

        3
        & \click   & \noclick & \noclick & \noclick & \noclick & \noclick & \click   & \noclick
        & \noclick & \click   & \noclick & \noclick & \noclick & \click   & \noclick & \noclick
        & \(2\) \\

        4
        & \click & \click   & \click & \click & \noclick & \click & \click & \click
        & \click & \noclick & \click & \click & \click   & \click & \click & \click
        & \(7\) \\

        5
        & \noclick   & \noclick & \noclick & \noclick & \click & \noclick & \noclick & \noclick
        & \noclick   & \noclick & \noclick & \noclick & \click & \noclick & \noclick & \noclick
        & \(1\) \\

        6
        & \click     & \noclick   & \noclick   & \click & \noclick & \click & \click   & \click
        & \noclick   & \click     & \noclick   & \click & \noclick & \click & \noclick & \click
        & \textemdash \\

        \bottomrule
    \end{tabular}
    \caption { An example of trigger-based detector click patterns used to sort events to $n$ detected click number. Black dots indicate detector clicks; dashes denote events with unequal idler and signal detection events, which are excluded from the $n$-click-resolved analysis.}
    \label{table1}
\end{table*}

\section{Results}
\label{IV}

\begin{figure*}
    \centering
    \includegraphics[width=\textwidth]{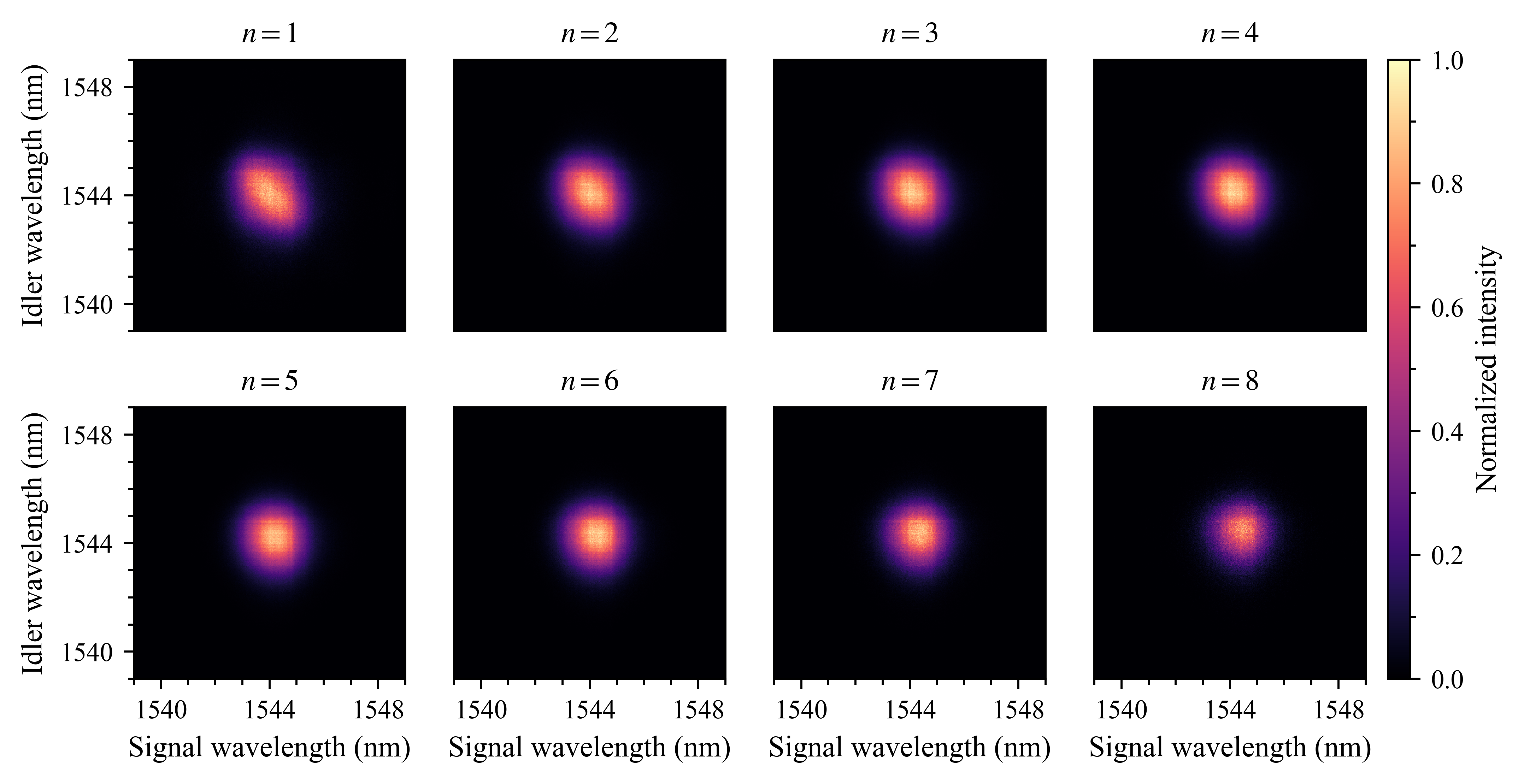}
    \caption{Constructed JSDs from detected $n$-click events with \(n=1,2,3,4,5,6,7,\) and \(8+\). The spectral distribution becomes progressively narrower and more circular as \(n\) increases, indicating reduced spectral correlations. For example, for \(n=2\), all possible signal and idler pairings are included: \(i_1s_1\), \(i_1s_2\), \(i_2s_1\), and \(i_2s_2\). Each histogram is normalized independently to its maximum.}
    \label{jsi_pnr}
\end{figure*}

Figure~\ref{jsi_pnr} presents the JSDs constructed from post-selected $n$-click events, for \(n=1,2,3,4,5,6,7,\) and \(8+\). All $n$-resolved histograms use the same spectral range, \SI{1539}{\nano\meter}--\SI{1549}{\nano\meter}, and bin size \SI{0.01}{\nano\meter}, and are independently normalized to their maxima, so that the histograms compare spectral distribution shapes rather than absolute event probabilities. For $n = 1$, the distribution is similar to the traditional two-photon JSI and shows the broadest and most strongly anti-correlated distribution, owing to the narrow pump bandwidth of \SI{0.5}{\nano\meter} used for this measurement. For $n>1$, each JSD represents all signal and idler combinations within the corresponding higher-order detected event. For example, for $n=5$, each accepted trigger contains five signal and five idler detections. All $5^2=25$ signal and idler combinations per trigger, $(i_p,s_q)$ with $p,q=1,\ldots,5$, are included. The labels $i_p$ and $s_q$ identify individual detections within each trigger and were assigned randomly during analysis. Here, we observe that, with increasing detected click number $n$, the JSD becomes progressively narrower in both signal and idler wavelength and less elongated along the anti-diagonal, indicating reduced spectral correlation between signal and idler relative to the JSD at $n = 1$. The $n=8+$ distribution exhibits increased statistical noise, consistent with the smaller number of detected photons. During the measurement, the pump power inside the waveguide was adjusted such that the eight-click coincidence probability stayed low (e.g., $\approx0.02\%$ at $(97.5 \pm 9.4)~\mu\mathrm{W}$), thereby suppressing contributions from events with more than eight clicks per arm.

\begin{figure}
    \centering
    \includegraphics[width=0.48\textwidth]{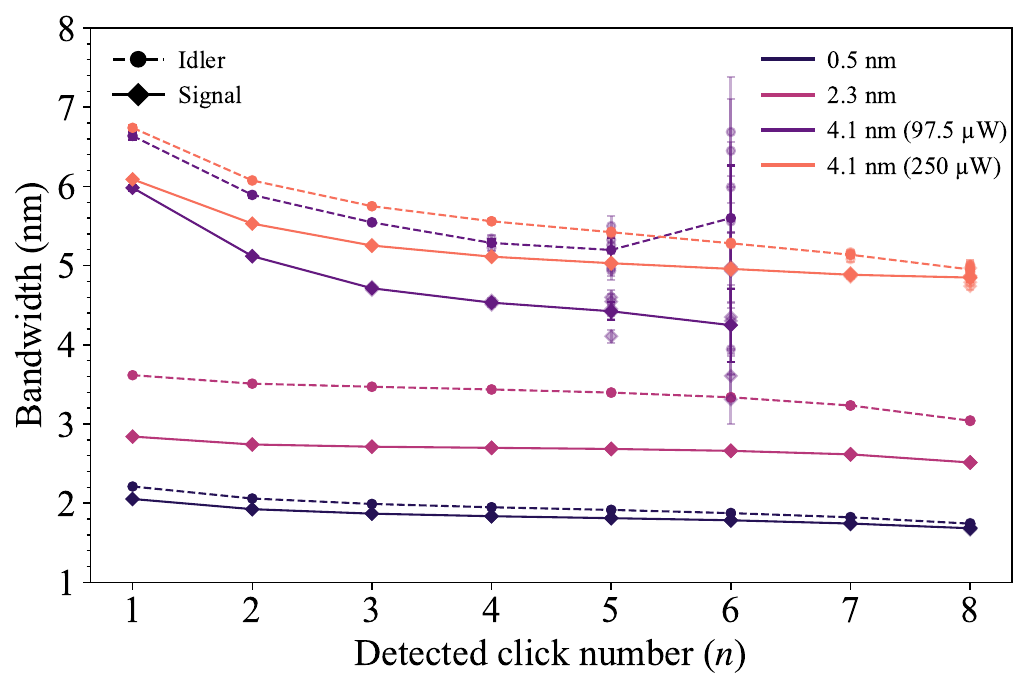}
    \caption{Signal and idler spectral bandwidths as a function of detected click number $n$ for pump bandwidths of \SI{0.5}{\nano\meter} (dark blue), \SI{2.3}{\nano\meter} (pink), and \SI{4.1}{\nano\meter} (purple, orange), showing spectral narrowing with increasing $n$. For each $n$, individual points show the bandwidths of all signal and idler detections within the accepted events, obtained from Gaussian fits to the respective marginal distributions; solid (dashed) lines connect the mean signal (idler) bandwidths, with error bars denoting the fit uncertainties.}
    \label{pumpbandwidth}
\end{figure}

To test whether the observed changes in spectral distribution persist under different source conditions, we repeated the measurements for three pump bandwidths while keeping the pump power inside the ppKTP waveguide chip approximately constant at $(97.5 \pm 9.4 )~\mu\mathrm{W}$. Figure~\ref{pumpbandwidth} shows the signal and idler spectral bandwidths, extracted from their respective marginal distributions, as a function of the detected click number $n$ for pump bandwidths of \SI{0.5}{\nano\meter} (dark blue), \SI{2.3}{\nano\meter} (pink), and \SI{4.1}{\nano\meter} (purple). Measurements from all three pump bandwidths were analysed for 200 million triggers. For each detected click number $n$, the points show the bandwidths of all individual signal and idler detections within the accepted events (e.g., four signal and four idler bandwidth values for $n = 4$), extracted from Gaussian fits to their respective marginal distributions; the solid (dashed) lines connect the mean signal (idler) bandwidths, and the error bars denote the Gaussian-fit uncertainties. The three pump bandwidths were deliberately chosen to preserve a measurable multimode contribution, allowing us to study how the multimode spectral structure changes across higher-order photon-number events. Despite the same pump power inside the waveguide, the mean photon number of the generated signal (and idler) modes per pulse, differed across the three pump bandwidths, yielding $22.3795 \pm 0.0003$ ($ 22.5105 \pm 0.0003$), $38.3152 \pm 0.0006$ ($39.8210 \pm 0.0006$), and $ 9.4425 \pm 0.0008$ ($9.5570 \pm 0.0008$), for the signal (idler), respectively. This is due to the different spectral overlap between the pump and phase-matching functions, which affects the photon-pair generation efficiency. For those same pump bandwidths, the corresponding $g^{(2)}(0)$ values for the signal (idler) were $1.513 \pm 0.007$ ($1.495 \pm 0.007$), $1.481 \pm 0.020$ ($1.430 \pm 0.020$), and $1.374 \pm 0.005$ ($1.349 \pm 0.004$), all below the ideal single-mode value of $g^{(2)}(0) = 2$. These values reflect the multimode nature of the generated states and the interplay between brightness, purity and multimode character of a SPDC source. For the \SI{4.1}{\nano\meter} pump bandwidth, the photon-pair generation rate at $(97.5 \pm 9.4 )~\mu\mathrm{W}$ was insufficient to obtain enough counts with our experimental setup (Fig.~\ref{exp_setup}) to measure the single-photon bandwidths using the same 200 million trigger analysis as for the other pump bandwidths, particularly for the detected click numbers $n > 4$. Rather than extending the data acquisition time, we increased the pump power within the waveguide to approximately $(250.0 \pm 24.1 )~\mu\mathrm{W}$, allowing us to collect sufficient counts. The results at this higher power are shown as the second curve for the \SI{4.1}{\nano\meter} pump bandwidth in Fig.~\ref{pumpbandwidth} in orange. For all three pump bandwidths (and across different pump powers), both the signal and idler spectral bandwidths decrease with increasing detected click number $n$. This consistent trend indicates that the spectral narrowing at higher-order detected events persists under different pump conditions. The slight difference in the single-photon bandwidths for the same \SI{4.1}{\nano\meter} pump bandwidth at different powers is attributed to the increased parametric gain at higher pump power, which influences the spectral bandwidth of the generated photons, as reported in previous studies~\cite{Luo2026,Spasibko2012,farella2024}. 

\subsection{Comparison with the traditional two-photon JSI}

\begin{figure}
    \centering
    \includegraphics[width=0.45\textwidth]{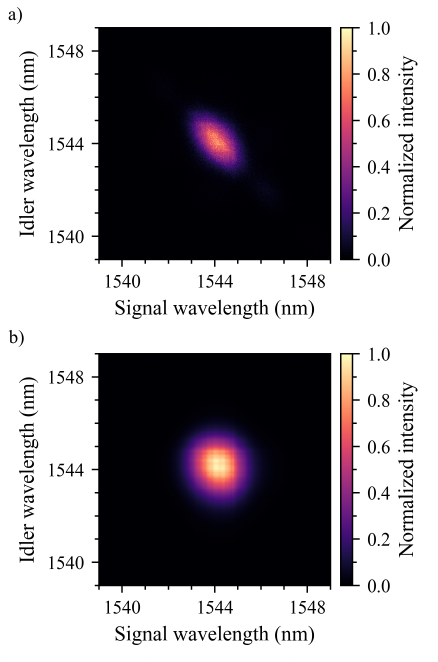}
    \caption{(a) Traditional JSI at \SI{0.5}{\nano\meter} pump bandwidth, measured at $(8.9 \pm 0.9)~\mu\mathrm{W}$ pump power inside the waveguide using a single SNSPD without spatial multiplexing, and (b) the JSI obtained from the same dataset used to plot JSDs shown in Fig.~\ref{jsi_pnr} at $(97.5 \pm 9.4)~\mu\mathrm{W}$ pump power inside the waveguide for the same pump bandwidth without higher-order photon-number post-selection.}
    \label{jsi-compare}
\end{figure}

Traditional JSI measurements show different spectral correlations between signal and idler for different pump bandwidths~\cite{Eckstein2011}. Figure~\hyperref[jsi-compare]{\ref*{jsi-compare}(a)} shows the traditional two-photon JSI measurement at \SI{0.5}{\nano\meter} pump bandwidth, measured at $(8.9 \pm 0.9)~\mu\mathrm{W}$ pump power inside the waveguide, with a single SNSPD (without spatial multiplexing); it exhibits pronounced anti-diagonal correlations. For this reason, the results from this pump bandwidth are used for the QPNR higher-order joint spectral measurements (Fig.~\ref{jsi_pnr}), where the progressive narrowing and circularization of the JSDs with increasing $n$ are much more clearly visible. Figure~\hyperref[jsi-compare]{\ref*{jsi-compare}(b)} shows the JSI obtained from the same 200 million trigger data set at $(97.5 \pm 9.4 )~\mu\mathrm{W}$ for the same pump bandwidth without higher-order photon-number post-selection, where all eight detection channels of each arm are combined into one effective signal and one effective idler detector. This is similar to a traditional JSI measurement just performed at higher pump power with one SNSPD (without spatial multiplexing). Compared with Fig.~\hyperref[jsi-compare]{\ref*{jsi-compare}(a)}, the JSI in Fig.~\hyperref[jsi-compare]{\ref*{jsi-compare}(b)} appears much closer to a factorizable distribution, consistent with the result reported in Ref.~\cite{Luo2026}. The increased parametric gain at higher pump power leads to a higher mean photon number and a broader spectral distribution, so a traditional two-photon JSI measurement performed at high mean photon number may suggest an almost factorizable source. Meanwhile, our measurement reveals a different picture, the QPNR JSD at $n = 1$ in Fig.~\ref{jsi_pnr} recovers the anti-diagonal correlation pattern, and with increasing $n$ the distribution becomes narrower and more circular. The JSI of Fig.~\hyperref[jsi-compare]{\ref*{jsi-compare}(a)} and the $n=1$ distribution of Fig.~\ref{jsi_pnr} are not expected to be identical, since they were measured at different mean photon number, which can influence the spectral bandwidth~\cite{Luo2026,Eckstein2011}.Our results therefore reveal spectral narrowing and reduced correlations as $n$ increases, that would otherwise remain hidden in a traditional two-photon JSI measurement.

\section{Discussion}

\begin{figure}
   \centering
    \includegraphics[width=0.50\textwidth]{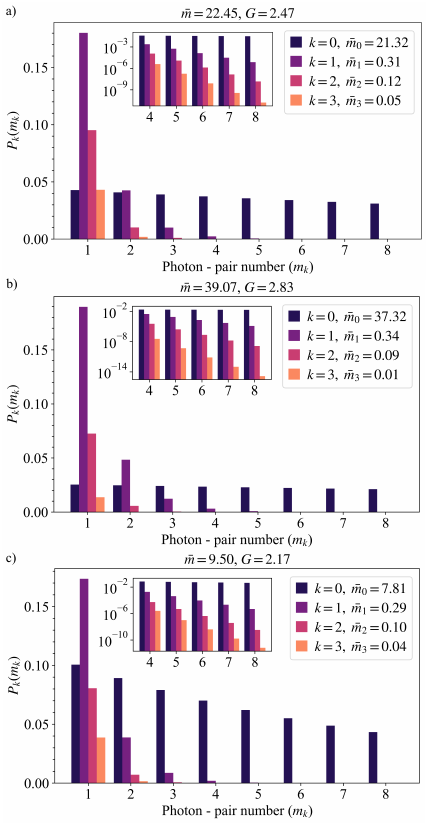}
    \caption{Simulated mode-resolved photon-pair probability distributions $P_k(m_k)$ for the first four spectral modes, $k=0,1,2,3$, for pump bandwidths of \SI{0.5}{\nano\meter} (a), \SI{2.3}{\nano\meter} (b), and \SI{4.1}{\nano\meter} (c). The corresponding mean photon numbers of the source (average of the signal and idler values reported in Sec.~\ref{IV}) and the respective parametric gains are indicated above each plot. The main plots show the probability of generating $m_k=1,2,\ldots,8$ photon pairs in each mode, while the logarithmic insets highlight the higher photon-pair number region $m_k=4,5,\ldots,8$. Note that horizontal axis $m_k \neq n $.  In all three cases, the contribution of the higher-order modes decreases rapidly, while the fundamental mode remains dominant, with increasing $m_k$,}
    \label{theory-plots}
\end{figure}

To understand the observed photon-number-dependent change of the JSDs from Fig.~\ref{jsi_pnr}, we discuss the source in terms of a qualitative multimode Schmidt-mode-resolved model. Although our experiment operates by strongly pumping the SPDC source, our measurement is still below the pump-depletion regime. At sufficiently high gain, time-ordering effects can modify the effective mode transformations~\cite{QuesadaSipe2015,Christ2013,QuesadaSipe2014}; however for analytical tractability, we discuss a baseline model in which the pump is undepleted, time-ordering corrections are neglected, and squeezing phases are absorbed into the mode definitions. Under these assumptions the multimode SPDC state can be written as~\cite{ChristSilberhorn2012,Mauerer2009}
\begin{equation}
    |\Psi\rangle = \bigotimes_k\left[\operatorname{sech}(r_k)\sum_{m_k=0}^{\infty}\tanh^{m_k}(r_k) |m_k\rangle_{\mathrm{s},k}|m_k\rangle_{\mathrm{i},k}\right],
\end{equation}
where $m_k$ is the number of photon pairs occupying the $k$th Schmidt mode pair~\cite{Christ2011,ChristSilberhorn2012,Mauerer2009} and $r_k = G \lambda_k$ is the squeezing parameter of the $k$th mode pair, with $G$ the
overall parametric gain and $\lambda_k$ the Schmidt amplitude coefficient~\cite{gerry_knight_2005,Mauerer2009}. The mean photon number in the $k$th mode of either arm is $\bar{m}_k = \sinh^2(G\lambda_k)$, and the mean photon number of the source is $\bar{m} = \sum_k \bar{m}_k$. We post-select on the detection of exactly $n$ click in each arm. Our multiplexed QPNR scheme resolves the total detected click number $n$ (up to $n = 8+$), but does not resolve the Schmidt mode $k$ occupied by each photon. Consequently, the outcome $n$ comprises all Schmidt-mode occupations $\{m_k\}$ satisfying $\sum_k m_k = n$, and the corresponding projector onto the $n$-click subspace of one arm (e.g., the signal arm) is
\begin{equation}
\hat{\Pi}_n^{(s)} = \sum_{\{m_k\}:\,\sum_k m_k = n}
|\{m_k\}\rangle_s \langle\{m_k\}| ,
\end{equation}
with $|\{m_k\}\rangle_s = \bigotimes_k |m_k\rangle_{s,k}$. Assuming an ideal, lossless
detection scheme that does not resolve the Schmidt modes, the probability of the outcome $n$ is $P_n(\{\bar{m}_k\}) = \langle\Psi|\hat{\Pi}_n^{(s)}\hat{\Pi}_n^{(i)}|\Psi\rangle$, which reduces to the convolution
\begin{equation}
P_n(\{\bar{m}_k\}) = \sum_{\{m_k\}:\,\sum_k m_k = n} \prod_k P_k(m_k),
\label{pn}
\end{equation}
where each Schmidt mode exhibits a thermal probability distribution~\cite{Mauerer2009}
\begin{equation}
P_k(m_k) = \frac{\bar{m}_k^{m_k}}{(1+\bar{m}_k)^{m_k+1}}.
\end{equation}
While the convolution of Eq.~\eqref{pn} describes the photon-number statistics of the source as a whole, as studied in Ref.~\cite{Mauerer2009}, the mode-resolved photon-pair probability distribution $P_k(m_k)$ reveals how each spectral mode individually contributes to the different photon-pair number. Figure~\hyperref[theory-plots]{\ref*{theory-plots}(a)-(c)} shows the simulated $P_k(m_k)$ for three pump bandwidths, for photon-pair number $m_k=1,2,\ldots,8$ and for the first four spectral modes, $k= 0,1,2,3$. For visualization, $m_k$ is plotted over the same numerical range as the experimentally detected click number events $n=1,2,\ldots,8+$; however, the two quantities have different meanings. Here, $n$ denotes the post-selected detected click number satisfying $n_{\mathrm{s}}=n_{\mathrm{i}}=n$, whereas $m_k$ denotes the number of photon pairs occupying the $k$th Schmidt mode pair. 

Recent studies have shown that the $g^{(2)}(0)$ can be sensitive to changes in the multimode structure caused by internal loss, highlighting that $g^{(2)}(0)$-based and JSI-based characterizations are not generally equivalent but provide complementary information about the source~\cite{KopylovPRR2025}. Performing singular-value decomposition (SVD) on the JSDs of Fig.~\ref{jsi_pnr} to extract quantities such as the purity or Schmidt number ($K$) would not be meaningful as the measurement is performed at high mean photon number, and each plotted JSD is a post-selected density assembled from all possible signal and idler combinations per trigger within one event. However, for the simulated plots (Fig.~\hyperref[theory-plots]{\ref*{theory-plots}(a)-(c)}), for each pump bandwidth, the $\lambda_k$ values are obtained independently from the traditional two-photon JSI measurement (e.g., for the \SI{0.5}{\nano\meter} pump bandwidth, see Fig.~\hyperref[jsi-compare]{\ref*{jsi-compare}(a)}) and by performing SVD over them we obtain the effective spectral-mode weights. These $\lambda_k$ values are then used to determine the parametric gain $G$ corresponding to the  experimentally measured mean photon number of the source for each pump bandwidth at power inside the waveguide $(97.5 \pm 9.4)~\mu\mathrm{W}$. Since the measured mean photon numbers for the signal and idler are nearly equal (see Sec.~\ref{IV}), the mean photon number of the source is taken as their average for each pump bandwidth for the qualitative photon-number-resolved Schmidt-mode distribution model (Fig.~\hyperref[theory-plots]{\ref*{theory-plots}(a)-(c)}). These values of $\lambda_k$ and $G$ are later used to calculate $P_k(m_k)$ and to observe how the occupation probabilities of the individual spectral modes change with increasing photon-pair number. Although some higher-order modes ($k > 0$) can exhibit a larger probability at $m_k=1$, this does not imply that they dominate the source. Their mean occupations remain much smaller than that of the fundamental mode ($k = 0$). Because these low mean occupation modes dominate at small $m_k$, their probabilities decrease rapidly as photon-pair number $m_k$ increases. In contrast, the fundamental mode has a much larger mean occupation; its probability therefore decreases much more slowly and dominates at higher values of $m_k$. The logarithmic inset in Fig.~\hyperref[theory-plots]{\ref*{theory-plots}(a)-(c)} highlights this behavior for $m_k=4,5,\ldots,8$. The contributions from the higher-order modes fall by several orders of magnitude, whereas the fundamental mode remains appreciable across the full range. This illustrates the preferential contribution of the fundamental mode to higher-order photon-pair number in the multimode SPDC state. Even in the presence of significant losses in this system, we expect the analysis to hold since each mode is affected equally by the loss, with no change to the underlying nature of the statistics (i.e., thermal photon statistics remain thermal under loss, just with a different mean)(see the supplemental material of Ref.~\cite{PhysRevA.100.041802}).

In our analysis, post-selection on equal detected click numbers, $n_{\mathrm{s}}=n_{\mathrm{i}}=n$, is used to isolate equal signal and idler events originating from the same trigger, so that the corresponding wavelengths can be grouped and analyzed as n-resolved JSDs. The QPNR distribution per arm before and after the post-selection follow overall same distribution with increasing $n$, indicating that the post-selection preserves the qualitative photon-number statistics while selecting the events relevant for the joint spectral analysis. The $P_k(m_k)$ distributions provide a physical interpretation of the observed spectral evolution. Although $m_k \neq n $, Fig.~\hyperref[theory-plots]{\ref*{theory-plots}(a)-(c)} show that higher-order photon-pair numbers increasingly favor the fundamental Schmidt mode, whereas the contributions of higher-order modes fall rapidly. We therefore expect higher-order photon-number events to contain an increasingly strong contribution from the dominant fundamental spectral mode. This is consistent with the experimentally observed narrowing and increased circularity of the JSDs as $n$ increases. In this sense, the post-selected joint spectral measurements provide experimental access to the higher-order photon-number dependent spectral change, while the $P_k(m_k)$ distributions explain the same trend in terms of the underlying multimode multiphoton SPDC structure.

\section{Conclusion}

In conclusion, we demonstrate higher-order joint spectral measurements of a strongly pumped multimode SPDC source by constructing JSDs post-selected on equal detected signal and idler events, $n_s = n_i = n$, reaching at least eight photons in each arm. To our knowledge, this constitutes the first quasi-photon-number-resolved higher-order joint spectral measurement of a multimode multiphoton SPDC source. With increasing $n$ from $n=1,2,\dots,8+$, the JSDs become progressively narrower and more circular compared with the JSD at $n=1$, and the same trend is observed for different pump bandwidths and powers, demonstrating that the effect persists under different spectral and brightness conditions of the source. 

To interpret this behavior, we described the source in terms of its multimode Schmidt structure and simulated the mode-resolved photon-pair probability distributions $P_k(m_k)$. The distributions demonstrate that the higher-order photon-pair number are increasingly dominated by the fundamental spectral mode, while contributions from higher-order modes decrease. Although the photon-pair number $m_k$ is not directly equivalent to the experimentally detected click number $n$, this modal tendency is qualitatively consistent with the progressive spectral narrowing observed in the post-selected higher-order photon-number events. Our results show that QPNR higher-order joint spectral measurements provide access to changes in the spectral correlation and the modal structure of multiphoton SPDC beyond that available from conventional two-photon JSI characterization, and offer a route toward a more complete characterization of bright multimode multiphoton quantum light sources.

\begin{acknowledgments}

The authors thank Nina A. Lange, Niklas Lamberty, Denis A. Kopylov, Steve Kolthammer, Rory P. D. Hatfield, and L. Krister Shalm for fruitful discussions. This work was funded by the European Union (ERC, QuESADILLA, 101042399). Views and opinions expressed are however those of the author(s) only and do not necessarily reflect those of the European Union or the European Research Council Executive Agency. Neither the European Union nor the granting authority can be held responsible for them.

\end{acknowledgments}

\section*{Data Availability}

The data that support the results of this paper are openly available in Zenodo at \href{https://doi.org/10.5281/zenodo.24942281}{10.5281/zenodo.24942281}.

\section*{APPENDIX: DCM Calibration and Characterization}

\begin{figure}
    \includegraphics[width=0.48\textwidth]{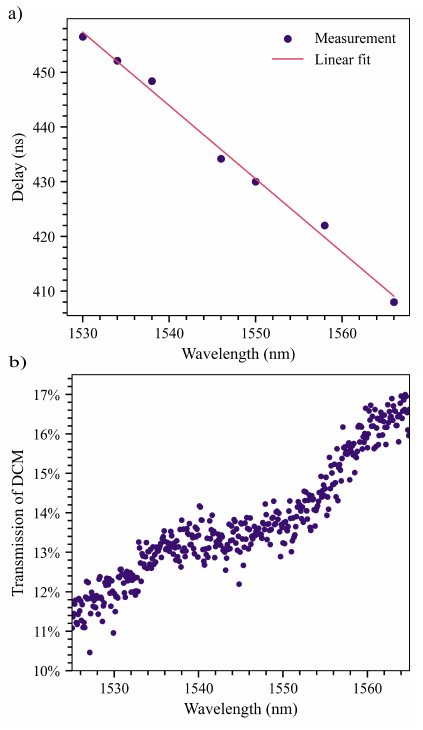}
    \caption{(a) Time to wavelength calibration and (b) wavelength-dependent transmission characterization of the DCM}
    \label{dcm}
\end{figure}

The operation range of the DCM is \SI{1525}{\nano\meter} - \SI{1565}{\nano\meter}. Due to the wavelength dependent dispersion of the DCM, photons at different wavelengths experience different propagation delays and therefore arrive at different times. The time to wavelength mapping was calibrated independently with telecom pulsed beam (see Fig.~\hyperref[dcm]{\ref*{dcm}(a)}). For different wavelength, the pulse propagation time through the experimental path was measured relative to the laser trigger, providing the arrival-time dependence on wavelength required for spectral reconstruction. We measured DCM dispersion of approximately $-1340 \pm 50 ~\mathrm{ps/nm}$. The inverse of DCM dispersion gives the time to wavelength conversion factor $\left|\frac{d\lambda}{dt}\right|\simeq (7.46 \pm 0.28)\times10^{-4}~\mathrm{nm/ps}$. 

Further the wavelength dependent transmission of the DCM was characterized separately using a telecom continuous wave laser by measuring the optical power before and after the DCM (see Fig.~\hyperref[dcm]{\ref*{dcm}(b)}). The transmission was obtained as $T_{\mathrm{DCM}}(\lambda) = \frac{P_{\mathrm{out}}(\lambda)}{P_{\mathrm{in}}(\lambda)}$. This measured response of DCM was used to correct the reconstructed spectra of idler and signal for the wavelength dependent loss of the DCM.

\bibliography{references}

\end{document}